\documentclass[conference]{IEEEtran}
\IEEEoverridecommandlockouts
\usepackage{cite}
\usepackage{amsmath,amssymb,amsfonts}
\usepackage{algorithmic}
\usepackage{graphicx}
\usepackage{textcomp}
\usepackage{xcolor}
\def\BibTeX{{\rm B\kern-.05em{\sc i\kern-.025em b}\kern-.08em
    T\kern-.1667em\lower.7ex\hbox{E}\kern-.125emX}}

\usepackage{stfloats}
\usepackage{multirow}
\usepackage{algorithm}
\usepackage{algorithmic}
\usepackage{makecell}
\definecolor{mybrown}{RGB}{139,69,19}
\definecolor{brown2}{RGB}{160,90,40}
\definecolor{darkgreen}{RGB}{0,150,0}
\definecolor{blue1}{RGB}{0,0,150}
\definecolor{blue2}{RGB}{0,100,240}
\definecolor{red1}{RGB}{240,0,10}

\begin{document}

\title{Fed-LgDb: Loss-guided and Distance-based Client Selection for Robust IoV Federated Learning\\
}

\author{
	\IEEEauthorblockN{Kasun Eranda Wijethilake\IEEEauthorrefmark{1}, Adnan Mahmood\IEEEauthorrefmark{1}, Yingxun Wang\IEEEauthorrefmark{2}, Manoj Madushanka Perera\IEEEauthorrefmark{1}, and Quan Z. Sheng\IEEEauthorrefmark{3}}
\IEEEauthorblockA{\IEEEauthorrefmark{1}School of Computing, 
Macquarie University, 
Sydney, NSW 2109, Australia \\}
\IEEEauthorblockA{\IEEEauthorrefmark{2}Faculty of Computer and Information Engineering, 
	Qilu Institute of Technology, 
	Jinan, 250200, P.R.China \\}

\IEEEauthorblockA{\IEEEauthorrefmark{3}Beijing Normal–Hong Kong Baptist University, 
	Zhuhai, Guangdong, P.R.China \\}

\thanks{Corresponding Author: Adnan Mahmood
(adnan.mahmood@mq.edu.au)}
}

\maketitle

\begin{abstract}
The Internet of Vehicles (IoV) enables connected vehicles to collaboratively support intelligent transportation applications, i.e., cooperative perception, traffic prediction, and autonomous driving. Federated Learning (FL) is a promising paradigm for such networks, allowing vehicles to train global models while keeping raw data local, thus preserving privacy. However, IoV FL systems are highly vulnerable to adversarial attacks, where compromised vehicles manipulate model updates and disrupt the global learning process, affecting system reliability and safety. Ensuring robustness against such attacks is therefore critical. In this paper, we propose Fed-LgDb (Loss-guided and Distance-based Client Selection for Robust IoV Federated Learning), a hierarchical two-stage client selection framework designed to enhance robustness in adversarial settings. In the first stage, the server performs a lightweight loss-guided candidate selection based on previous-round losses, prioritizing statistically representative clients to reduce the candidate search space for subsequent verification before local training. After training, a distance-based second-stage client selection mechanism performs model consistency verification by computing Euclidean distances between client model parameters to select majority-consistent updates for aggregation. This hierarchical design improves robustness while reducing the computational cost of pairwise model comparisons by applying distance-based verification only to the reduced candidate set. Experimental results show that the proposed hierarchical two-stage framework significantly improves robustness over the state-of-the-art methods against various adversarial attacks, i.e., Gaussian, Same-Value, and Sign-Flip, in IoV FL systems.

\end{abstract}


\section{Introduction}
The rapid development of intelligent transportation systems has led to the emergence of the Internet of Vehicles (IoV), wherein, vehicles, roadside infrastructure, and cloud services collaboratively exchange information to improve road safety, traffic efficiency, and driving intelligence \cite{IoVSurvey_Arash_BigData_2026}. Modern vehicles are equipped with numerous sensors, i.e., cameras, radars, LiDARs, and GPS modules, that generate large volumes of data describing driving environments and traffic conditions, enabling advanced machine learning applications, i.e., traffic prediction, cooperative perception, and autonomous driving. However, centralized learning approaches require transferring large volumes of raw data to central servers, leading to privacy concerns, communication overhead, and scalability challenges.

Federated Learning (FL) enables clients to collaboratively train a global model while keeping data local \cite{FLSurvey_Kasun_CN_2026}, sharing only model updates with a central server, making it suitable for IoV networks \cite{FedCLF_WIJE_ADMA_2024}. However, FL in IoV faces robustness challenges, as adversarial participants may manipulate updates by injecting noise, sending abnormal parameters, or reversing gradients, while the distributed and dynamic nature of IoV makes detecting such malicious updates difficult \cite{SurveyFLSecurityThreats_2025}. Traditional FL algorithms, i.e., Federated Averaging (FedAvg) \cite{FL-FedAvg-McMahan-AISTATS-2017}, rely on random client selection and simple averaging, making them vulnerable to adversarial updates. Although many studies focus on robust aggregation \cite{FL_RobustAggregation_SHAO_2026}, most verify robustness only after local training. In dynamic IoV networks, efficient client selection before aggregation can reduce the search space for subsequent robustness verification while improving computational efficiency.


Motivated by this, we propose Fed-LgDb, a hierarchical two-stage client selection framework for robust FL in IoV networks. The first stage employs a lightweight loss-guided candidate selection mechanism based on previous-round losses to reduce the candidate search space for subsequent model consistency verification. The second stage applies a distance-based model consistency verification using Euclidean distance between model parameters to select majority-consistent updates for aggregation. This hierarchical design improves robustness while reducing computational cost of pairwise model comparisons with minimal overhead and easy integration into existing FL systems. Experiments demonstrate improved robustness against Gaussian, Same-Value, and Sign-Flip attacks. The main contributions of this paper are as follows:

\begin{itemize}
\item A lightweight loss-guided candidate selection mechanism that reduces the search space for subsequent model consistency verification;
\item A distance-based client selection mechanism using model consistency verification to select majority-consistent updates for robust aggregation; and,
\item Extensive evaluation under multiple adversarial attacks across diverse datasets demonstrating improved robustness in IoV federated learning.

\end{itemize}

The remainder of this paper is organized as follows. Section \ref{Sec 2} provides a review of the related work pertinent to FL in the context of IoV and robust aggregation. Section \ref{Sec 3} presents the envisaged system design of the Fed-LgDb framework including the system model and the two-stage client selection mechanism. Section \ref{Sec 4} describes the experimental setup and evaluates the performance of Fed-LgDb framework under various attack scenarios and datasets. Finally, Section \ref{Sec 5} concludes the paper and discusses potential directions for future research.

\section{Related Work} 
\label{Sec 2}

FL has been widely investigated as a distributed machine learning paradigm for collaborative model training without sharing of raw data. In IoV networks, FL enables vehicles to locally train models using onboard sensor data while sharing only models' updates with a central server. However, the distributed and open nature of IoV networks makes FL systems vulnerable to adversarial participants that manipulate models' updates and degrade a global model's performance. Improving robustness against such malicious clients has therefore become a key research focus \cite{IoVSurvey_ALTHUNAYYAN_CN_2026}.

One line of research focuses on client selection and screening to improve robustness. Traditional FL relies on random sampling which may allow unreliable or malicious participants to enter the training process. Recent works instead evaluate clients using similarity signals and trust or reputation mechanisms. For instance, Sybil-aware approaches detect coordinated attacks using historical gradient similarity \cite{AttacksFL_Khedekar_PMC_2026}, whereas, IoV-oriented frameworks, e.g., FLARE, combine contribution verification with reputation-based selection \cite{FLIoV_Chai_Sensors_2026}. Other approaches use distance-based deviation metrics or historical reputation scores to prioritize consistent and reliable clients \cite{FLRepBasedCS_Su_Electronics_2025}. Whilst these strategies enhance resilience, filtering unreliable clients before local training remains challenging in dynamic IoV networks and many methods still rely on server-side inspection during or after aggregation.

Another research direction focuses on robust aggregation mechanisms to mitigate the impact of malicious updates. The widely used FedAvg algorithm is sensitive to adversarial attacks owing to its reliance on simple averaging. To address this, Byzantine-resilient methods, e.g., Krum, Multi-Krum, Trimmed Mean, and coordinate-wise median \cite{FL_Aggregation_KHAN_2025}, have been proposed to reduce the influence of abnormal updates. While effective, these methods operate only at the aggregation stage and assume that participating clients are reliable. More recent hybrid approaches combine client selection with adaptive aggregation. For instance, FedAA \cite{FedAA_HE_2025} introduces a framework with aggregation weights learned via reinforcement learning. However, its initial reliance on random client selection may still allow malicious participants into the training process. This limitation highlights the importance of incorporating robustness earlier in the client selection stage.

Motivated by this, we propose Fed-LgDb, a hierarchical two-stage client selection framework that enhances robustness through efficient candidate selection and model consistency verification. The first stage performs lightweight loss-guided candidate selection based on previous-round training losses to reduce the search space for subsequent verification before local training. The second stage performs distance-based model consistency verification using Euclidean distance between client models to select majority-consistent updates for aggregation.

\section{System Design} 
\label{Sec 3}

\begin{figure*}[t]
    \centering
    \includegraphics[width=0.9\textwidth]{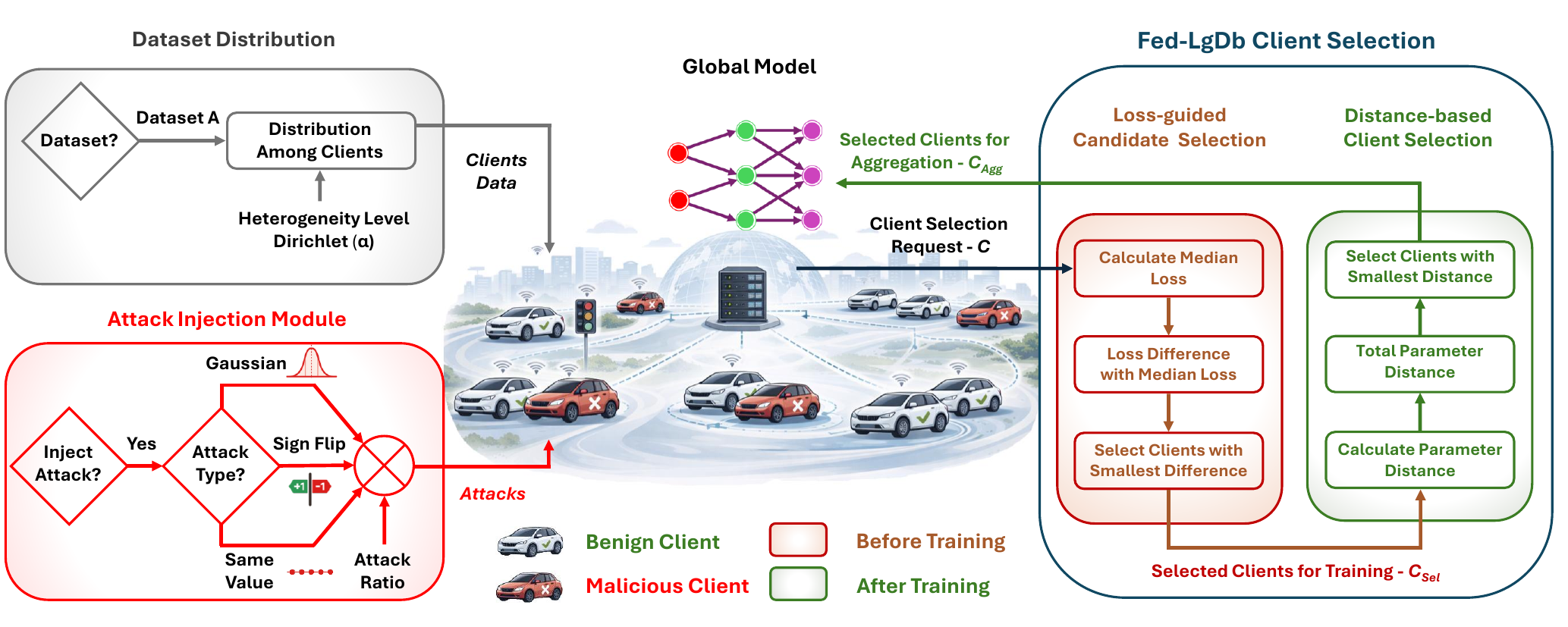}
    \caption{Fed-LgDb Loss-guided and Distance-based client selection for robust IoV FL.}
    \label{fig:Fed-LgDb Architecture}
\end{figure*}

This section presents the envisaged Loss-guided and Distance-based Client Selection framework (Fed-LgDb) designed to improve FL robustness in IoV networks. Fed-LgDb introduces a hierarchical two-stage client selection mechanism that performs candidate selection before local training and model consistency verification after training, improving robustness while reducing verification cost. Unlike conventional FL approaches that rely on random client sampling, the proposed framework combines statistical loss analysis with model similarity evaluation to identify majority-consistent client updates for global aggregation.

\subsection{Fed-LgDb Framework Overview}

To formalize the FL process, consider a system with \(K\) distributed clients. The global objective is to learn a model \(w\) by minimizing the weighted sum of local loss functions across all clients:
\begin{equation}\label{eq1}
\min_{w} \; F(w) = \sum_{k=\textit{1}}^{K} p_k \, F_k(w)
\end{equation}
wherein, the weight \(p_k\) represents the relative contribution of a client \(k\) defined as \(p_{k} = n_k/\sum_{j=1}^Kn_j\). Here, \(n_k\) denotes the number of data samples at client \(k\) and the local objective function is ascertained:
\begin{equation}\label{eq2}
F_k(w) = \mathbb{E}_{(x,y)\sim D_k} \left[ \ell(w; x, y) \right]
\end{equation}
here, $\ell(\cdot)$ implies the loss function and \(D_k\) represents the local dataset of a client \(k\).

However, in heterogeneous and adversarial IoV networks, directly optimizing this objective using randomly selected clients can degrade performance. This motivates the two-stage client selection Fed-LgDb framework illustrated in Fig. \ref{fig:Fed-LgDb Architecture}, consisting of a central server and distributed vehicular clients participating in the FL process. A key constituent of the framework is the Fed-LgDb Client Selection module, which is responsible for performing the hierarchical two-stage client selection process in each communication round. This module operates in two stages detailed in Section \ref{Stage 1} and Section \ref{Stage 2}.
The model updates of the selected clients are subsequently aggregated to update the global model. 

For simulation purposes, the framework also incorporates Dataset Distribution and Attack Injection modules to emulate realistic IoV conditions as described in Section IV. The overall training process is summarized in the Algorithm \ref{alg:fedlgdb}.

\begin{algorithm}[!b]
\caption{Fed-LgDb Two-Stage Client Selection}
\label{alg:fedlgdb}
\begin{algorithmic}[1]
\REQUIRE Available Clients $C$, Training Clients $C_{Sel}$, Training Client Count $K$, Aggregation Clients $C_{Agg}$, Aggregation Client Count $M$, Global Model $w^t$, Rounds $T$
\FOR{$t = \textit{1}$ to $T$}
    \IF{$t = \textit{1}$}
        \STATE $C_{Sel} \leftarrow C$
    \ELSE
        \STATE Compute $L_{\text{med}}^{t-\textit{1}}$ from previous round losses $\{L_i^{t-\textit{1}}\}$
        \STATE Compute $\Delta_i^{t-\textit{1}} = |L_i^{t-\textit{1}} - L_{\text{med}}^{t-\textit{1}}|$ for each $C_i \in C$
        \STATE $C_{Sel} \leftarrow \operatorname*{arg\,min}_{C_i \in C}^{K} \; \Delta_i^{(t-\textit{1})}$
    \ENDIF
    \STATE Broadcast $w^t$ to $C_{Sel}$
    \STATE Clients in $C_{Sel}$ train locally and send $w_i^t$
    \STATE Compute $d_{i,j}^{(t)} = \|w_i^t - w_j^t\|_\textit{2}$
    \STATE Compute $D_i^{(t)} = \sum_{j \in C_{Sel}, j \ne i} d_{i,j}^{(t)}$ for each $C_i \in C_{Sel}$
    \STATE $C_{Agg} \leftarrow \operatorname*{arg\,min}_{i \in C_{Sel}}^{M} \; D_i^{(t)}$
    \STATE Aggregate updates from $C_{Agg} $ to obtain $w^{t+\textit{1}}$
\ENDFOR
\end{algorithmic}
\end{algorithm}

\subsection{Stage 1: Loss-guided Candidate Selection} \label{Stage 1}

The first stage of the Fed-LgDb Client Selection module performs lightweight loss-guided candidate selection to prioritize clients for participation in the current communication round. This stage is executed prior to local training at a round \(t\) using the training losses of clients from the previous round \textit{(t-1)}. Let \(C=\{C_\textit{1}, C_\textit{2}, ..., C_N\}\) denote the set of available clients and \(L_\textit{i}^{t-\textit{1}}\) represent the training loss reported by client \(i\). To capture the central tendency of clients' behavior, the server computes the median loss across all the clients:

\begin{equation}\label{eq3}
L_{\textit{med}}^{t-\textit{1}}=median(\{L_i^{t-\textit{1}}\}_{\textit{i}=\textit{1}}^N)
\end{equation}

The deviation of each client’s loss from the median is then calculated as \(\Delta_\textit{i}^{t-\textit{1}} = |L_\textit{i}^{t-\textit{1}} - L_{\textit{med}}^{t-\textit{1}}|\). Clients are ranked based on their respective deviation values where smaller deviations indicate stronger alignment with the majority of clients. Accordingly, a subset of candidate clients is selected as:
\begin{equation}\label{eq4}
C_{Sel} = \operatorname*{arg\,min}_{C_i \in C}^{K} \; \Delta_\textit{i}^{(t-\textit{1})}
\end{equation}
where, \(K\) denotes the number of clients selected for participation in round \(t\).

The objective of this stage is to provide an efficient candidate selection mechanism rather than directly identifying malicious participants. Previous-round training losses provide a lightweight statistical criterion for prioritizing clients exhibiting optimization behaviour representative of the participating client population. Consequently, only the selected clients proceed to local training, reducing the search space for subsequent model consistency verification and the associated computational overhead. However, previous-round losses alone cannot reliably distinguish benign and adversarial clients, as loss is a scalar metric that cannot fully capture the high-dimensional characteristics of model updates. Consequently, clients with similar loss values may still produce substantially different model parameters, i.e., \(F_i(w_i^t) \approx F_j(w_j^t)\) while \(||w_i^t-w_j^t||_\textit{2} \gg 0\). Therefore, a second-stage model consistency verification mechanism is employed to evaluate the similarity of model updates before global aggregation.

\subsection{Stage 2: Distance-based Client Selection} \label{Stage 2}

To address the limitations of loss-guided candidate selection, Fed-LgDb introduces a distance-based client selection stage based on model consistency verification. This stage operates on the candidate clients \(C_{Sel}\) selected in Stage 1 after they complete local training and return their updated model parameters. It then validates the consistency of these model updates before aggregation. To quantify the consistency of client updates, the pairwise Euclidean distance between model parameters is computed as:
\begin{equation}\label{eq5}
d_{i,j}^{(t)} = ||w_i^{(t)} - w_j^{(t)}||_\textit{2}
\end{equation}
here, \(w_i^{(t)}\) denotes the model parameters of a client \(i \in C_{Sel}\). Then, for each client, an aggregate distance score is calculated: 
\begin{equation}\label{eq6}
D_i^{(t)} = \sum_{j \in C_{Sel}, j \ne i} d_{i,j}^{(t)}
\end{equation}

This score reflects how far a client’s update deviates from others in the parameter space, wherein, smaller values indicate stronger agreement with the majority of clients. Clients are ranked based on their aggregate distance scores and the final subset of clients selected for aggregation is given by:
\begin{equation}\label{eq7}
C_{Agg} = \operatorname*{arg\,min}_{i \in C_{Sel}}^{M} \; D_i^{(t)}
\end{equation}
wherein, \(M\) denotes the number of clients selected for aggregation. This stage retains the most consistent client updates, i.e., those closest to the majority, to enhance robustness against adversarial behavior. The selected updates are aggregated to form the global model. By combining lightweight candidate selection before training with model consistency verification before aggregation, Fed-LgDb separates computational efficiency from robustness. The first stage reduces the candidate search space using previous-round optimization behaviour, whereas, the second performs distance-based client selection using model consistency verification. This hierarchical strategy improves robustness while reducing pairwise comparison cost, making it suitable for large-scale IoV FL networks.

\begin{figure*}[t]
    \centering
    \includegraphics[width=1.9\columnwidth]{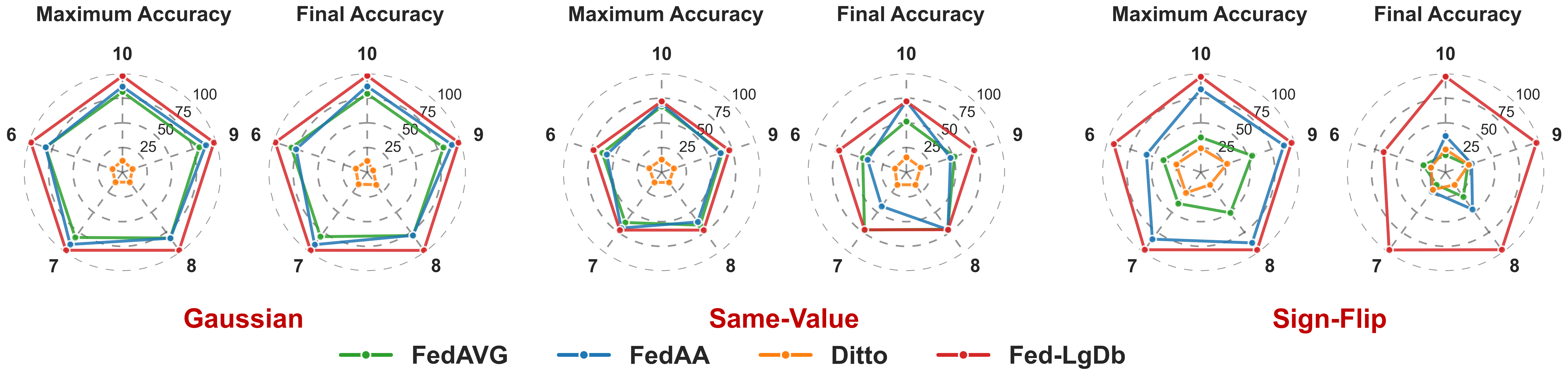}
    \caption{MNIST performance (maximum and final accuracies) under Byzantine attacks (Gaussian, same-value, sign-flip) at an attack ratio of \textit{0.5} for varying numbers of clients selected before training \textit{(10–6)} across FedAvg, Ditto, FedAA, and Fed-LgDb.}
    \label{fig:performance_under_different_client_selection}
    \end{figure*}

\section{Experimental Setup and Simulation Results} 
\label{Sec 4}

This section evaluates the effectiveness of the envisaged Fed-LgDb framework under various adversarial scenarios and training configurations. Experiments are conducted on four datasets: MNIST, FEMNIST, CIFAR-10, and VeRi-776 \cite{Veri776_dataset_LIU_2018}. The simulation involves \textit{100} clients for all datasets except for VeRi-776, wherein, \textit{20} clients are defined based on camera labels. To simulate realistic federated networks, data is distributed using a Dirichlet distribution with parameter \(\alpha=\textit{0.1}\) resulting in highly heterogeneous non-IID settings. Unless otherwise specified, \textit{10} clients are selected for training in Stage 1 and \textit{5} for aggregation in Stage 2. Fed-LgDb is compared vis-à-vis widely used baseline methods, i.e.,  FedAvg, FedAA, and Ditto \cite{FL_Ditto_LI_2021}, under Gaussian, Same-Value, and Sign-Flip attacks with varying attack ratios. Since experiments span multiple datasets, detailed results are presented for MNIST, whereas, cross-dataset performance is summarized in Section \ref{Cross-Dataset Performance Summary}.

\subsection{Adversarial Attack Model}

To assess robustness, we consider scenarios, where a fraction of clients behaves maliciously by manipulating models' updates. The attack setup is defined by the attack type and ratio, where only a subset of selected clients is adversarial in each round. Three common FL attack types are employed for this purpose \cite{FedAA_HE_2025}: Gaussian, Same-Value, and Sign-Flip.

\vspace{0.2 cm}
\noindent\textit{\textbf{Gaussian Attacks:}}
In a Gaussian attack, malicious clients inject random noise into their models' updates before sending them to the server. Instead of transmitting the genuine locally trained parameters, the adversarial client perturbs its update by adding noise sampled from a Gaussian distribution. This introduces random disturbances into the learning process and can degrade the quality of the aggregated global model. The manipulated update can be represented as $\tilde{w}_i^{t} = w_i^{t} + \mathcal{N}(\textit{0},\sigma^2)$, wherein, $w_i^{t}$ represents the original model parameters produced by a client $i$ at a communication round $t$, and $\mathcal{N}(\textit{0},\sigma^\textit{2})$ denotes Gaussian noise with mean \textit{0} and variance $\sigma^\textit{2}$.

\vspace{0.2 cm}
\noindent\textit{\textbf{Same-Value Attacks:}} In the Same-Value attack, malicious clients replace their respective trained models' updates with a vector containing identical constant values. Instead of transmitting the parameters obtained from local training, the adversarial client sends an update that is unrelated to the actual learning process. Such abnormal updates deviate significantly from legitimate clients' updates and can severely disrupt the aggregation process. The manipulated update can be expressed as $\tilde{w}_i^{t} = \alpha\textit{1}$, where $w_i^{t}$ and $\alpha$ is a constant value and \textit{1} represents a vector of ones with the same dimension as the model parameter vector.

\vspace{0.2 cm}
\noindent\textit{\textbf{Sign-Flip Attacks:}} The Sign-Flip attack represents a stronger adversarial strategy in which malicious clients reverse the direction of their models' updates before transmitting them to the server. By flipping the sign of the model parameters or gradients, the adversarial client attempts to push the global model in the opposite direction of the intended optimization objective. 
This attack can be represented as $\tilde{w}_i^{t} = -w_i^{t}$, where $w_i^{t}$ represents the original model parameters produced by client $i$ at communication round $t$.

\subsection{Impact of Training Client Selection}

\begin{figure*}[t]
    \centering
    \includegraphics[width=0.98\textwidth]{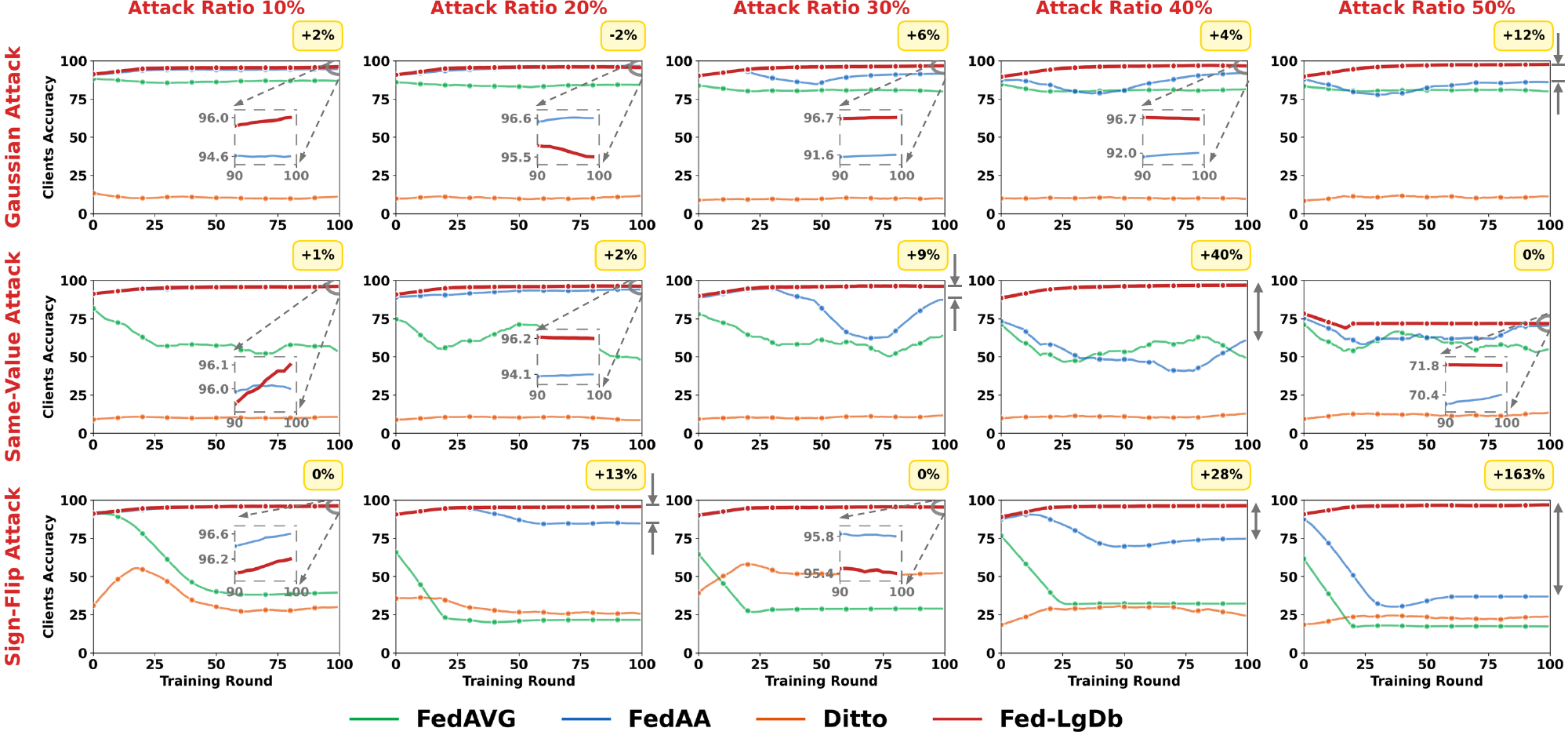}
    \caption{MNIST accuracy under Byzantine attacks (Gaussian, same-value, sign-flip) at varying attack ratios using FedAvg, FedAA, Ditto, and Fed-LgDb. Yellow-highlighted values indicate the percentage gain of Fed-LgDb over the next-best method.}
    \label{fig:Robustness against different client selection ratios}
\end{figure*}

Fig.  \ref{fig:performance_under_different_client_selection} depicts the impact of varying first-stage client selection from \textit{10} to \textit{6} on maximum and final accuracies, with \textit{5} clients aggregated under an attack ratio of \textit{0.5}. This stage affects only FedAA and Fed-LgDb, since FedAvg and Ditto do not use pre-training selection. Fed-LgDb consistently achieves the highest accuracy across all attack scenarios and maintains a stable polygon shape, indicating effective selection of majority-consistent clients even with fewer participants, with minor variation under the Sign-Flip attack. In contrast, FedAA shows performance degradation as selected clients decrease due to its random first-stage selection, which increases the likelihood of including malicious clients. Variations in FedAvg and Ditto are independent of this stage and stem from their aggregation mechanisms. Overall, Fed-LgDb outperforms all baselines while maintaining consistent performance.


\subsection{Robustness Under Different Attack Ratios}

Fig. \ref{fig:Robustness against different client selection ratios} illustrates the performance of different methods under Gaussian, Same-Value, and Sign-Flip attacks with varying attack ratios. Each row corresponds to a different attack type, whereas, each column represents a different attack ratio. The results demonstrate that the Fed-LgDb framework consistently achieves higher global accuracy compared to baseline approaches across all attack scenarios. Even as the proportion of malicious clients increases, Fed-LgDb maintains stable convergence behavior. This robustness is achieved through the hierarchical two-stage framework, wherein, Stage 1 first performs lightweight candidate selection to reduce the search space, followed by Stage 2 model consistency verification that selects updates most consistent with the majority before aggregation, improving robustness under adversarial conditions.

Compared to FedAvg that relies on simple averaging and is highly vulnerable to adversarial updates, Fed-LgDb significantly reduces the impact of malicious clients. Whilst FedAA introduces adaptive aggregation, its performance degrades at higher attack ratios as adversarial clients may still influence training before aggregation. Similarly, Ditto exhibits reduced stability under strong attacks. In contrast, Fed-LgDb effectively selects majority-consistent model updates and maintains stable model convergence even under highly adversarial conditions with consistently higher global accuracy.

\subsection{Cross-Dataset Performance Summary} \label{Cross-Dataset Performance Summary}

To further evaluate the generalizability of the Fed-LgDb framework, experiments were conducted on four datasets: MNIST, FEMNIST, CIFAR-10, and VeRi-776. The first three are widely used benchmark datasets in FL research and are commonly adopted to evaluate FL algorithms under heterogeneous data distributions. In addition, VeRi-776, a vehicle re-identification dataset designed for intelligent transportation and vehicular vision tasks, is included to evaluate the performance of the Fed-LgDb framework in scenarios closely related to IoV networks.

\begin{table*}[!t]
\centering
\caption{Performance summary under Byzantine attacks (Gaussian, same-value, sign-flip) across four datasets at an attack ratio of \textit{0.5} using FedAvg, FedAA, Ditto, and Fed-LgDb. The next-best method relative to Fed-LgDb is underlined, and “Gain over Next Best” is computed as ${(\text{Fed-LgDb} - \text{Next Best}}) / ({\text{Next Best}})\%$.}

\label{tab:dataset_summary}

\renewcommand{\arraystretch}{1.3}
\setlength{\tabcolsep}{6pt}

\begin{tabular}{l c c l ccccc ccccc}
\hline \hline
\multirow{5}{*}{\textbf{Dataset}} & \multirow{5}{*}{\textbf{Samples}} & \multirow{5}{*}{\textbf{Classes}} & \multirow{5}{*}{\textbf{\shortstack[]{\textbf{Attack} \\ \textbf{Types}}}} 
& \multicolumn{5}{c}{\textbf{Maximum Accuracy}} 
& \multicolumn{5}{c}{\textbf{Final Accuracy}} \\

\cline{5-14}

& & & 
& \rotatebox{90}{\textbf{FedAvg}}
& \rotatebox{90}{\textbf{FedAA}}
& \rotatebox{90}{\textbf{Ditto}}
& \rotatebox{90}{\textbf{\textcolor{blue1}{Fed-LgDb}}}
& \rotatebox{90}{\shortstack[l]{\textbf{Gain over } \\ \textbf{Next Best }}}

& \rotatebox{90}{\textbf{FedAvg}}
& \rotatebox{90}{\textbf{FedAA}}
& \rotatebox{90}{\textbf{Ditto}}
& \rotatebox{90}{\textbf{\textcolor{blue1}{Fed-LgDb}}}
& \rotatebox{90}{\shortstack[l]{\textbf{Gain over} \\ \textbf{Next Best}}}
\\

\hline\hline

\multirow{3}{*}{MNIST} 
& \multirow{3}{*}{70,000} 
& \multirow{3}{*}{10} 
& Gaussian   
& 83\% & \underline{88\%} & 12\% & \textbf{\textcolor{blue1}{98\%}} & \textbf{\textcolor{darkgreen}{11\% \textsuperscript{\tiny$\uparrow$}}} 
& 80\% & \underline{87\%} & 11\% & \textbf{\textcolor{blue1}{98\%}} & \textbf{\textcolor{darkgreen}{13\% \textsuperscript{\tiny$\uparrow$}}} \\

& & & Same-Value 
& 71\% & \underline{75\%} & 13\% & \textbf{\textcolor{blue1}{78\%}} & \textbf{\textcolor{darkgreen}{4\%  \textsuperscript{\tiny$\uparrow$}}}
& 52\% & \underline{72\%} & 15\% & \textbf{\textcolor{blue1}{72\%}} & -- \\

& & & Sign-Flip  
& 62\% & \underline{88\%} & 24\% & \textbf{\textcolor{blue1}{97\%}} & \textbf{\textcolor{darkgreen}{10\% \textsuperscript{\tiny$\uparrow$}}}
& 17\% & \underline{37\%} & 23\% & \textbf{\textcolor{blue1}{97\%}} & \textbf{\textcolor{darkgreen}{162\% \textsuperscript{\tiny$\uparrow$}}} \\
\hline

\multirow{3}{*}{FEMNIST} 
& \multirow{3}{*}{$\sim$805,000} 
& \multirow{3}{*}{62} 
& Gaussian   
& 83\% & \underline{87\%} & 8\% & \textbf{\textcolor{blue1}{96\%}} & \textbf{\textcolor{darkgreen}{10\% \textsuperscript{\tiny$\uparrow$}}}
& 77\% & \underline{80\%} & 8\% & \textbf{\textcolor{blue1}{96\%}} & \textbf{\textcolor{darkgreen}{20\% \textsuperscript{\tiny$\uparrow$}}} \\

& & & Same-Value 
& 76\% & \underline{90\%} & 8\% & \textbf{\textcolor{blue1}{96\%}} & \textbf{\textcolor{darkgreen}{7\% \textsuperscript{\tiny$\uparrow$}}}
& \underline{8\%} & 6\% & \underline{8\%} & \textbf{\textcolor{blue1}{96\%}} & \textbf{\textcolor{darkgreen}{1100\% \textsuperscript{\tiny$\uparrow$}}} \\

& & & Sign-Flip  
& 78\% & \underline{83\%} & 12\% & \textbf{\textcolor{blue1}{96\%}} & \textbf{\textcolor{darkgreen}{16\% \textsuperscript{\tiny$\uparrow$}}} 
& 61\% & \underline{66\%} & 10\% & \textbf{\textcolor{blue1}{96\%}} & \textbf{\textcolor{darkgreen}{45\% \textsuperscript{\tiny$\uparrow$}}} \\
\hline

\multirow{3}{*}{CIFAR-10} 
& \multirow{3}{*}{60,000} 
& \multirow{3}{*}{10} 
& Gaussian   
& 79\% & \underline{83\%} & 5\% & \textbf{\textcolor{blue1}{90\%}} & \textbf{\textcolor{darkgreen}{8\% \textsuperscript{\tiny$\uparrow$}}} 
& \underline{78\%} & 76\% & 5\% & \textbf{\textcolor{blue1}{90\%}} & \textbf{\textcolor{darkgreen}{15\% \textsuperscript{\tiny$\uparrow$}}} \\

& & & Same-Value 
& 76\% & \underline{83\%} & 14\% & \textbf{\textcolor{blue1}{89\%}} & \textbf{\textcolor{darkgreen}{7\% \textsuperscript{\tiny$\uparrow$}}}
& \underline{83\%} & 74\% & 16\% & \textbf{\textcolor{blue1}{89\%}} & \textbf{\textcolor{darkgreen}{7\%  \textsuperscript{\tiny$\uparrow$}}} \\

& & & Sign-Flip  
& 82\% & \underline{85\%} & 10\% & \textbf{\textcolor{blue1}{89\%}} & \textbf{\textcolor{darkgreen}{5\% \textsuperscript{\tiny$\uparrow$}}}
& 29\% & \underline{33\%} & 10\% & \textbf{\textcolor{blue1}{89\%}} & \textbf{\textcolor{darkgreen}{170\% \textsuperscript{\tiny$\uparrow$}}} \\
\hline

\multirow{3}{*}{VeRi-776} 
& \multirow{3}{*}{50,000} 
& \multirow{3}{*}{776} 
& Gaussian   
& \underline{76\%} & 74\% & 4\% & \textbf{\textcolor{blue1}{95\%}} & \textbf{\textcolor{darkgreen}{25\% \textsuperscript{\tiny$\uparrow$}}} 
& 19\% & \underline{28\%} & 0\% & \textbf{\textcolor{blue1}{97\%}} & \textbf{\textcolor{darkgreen}{246\% \textsuperscript{\tiny$\uparrow$}}}\\

& & & Same-Value 
& 67\% & \underline{94\%} & 10\% & \textbf{\textcolor{blue1}{91\%}} & \textbf{\textcolor{red1}{-3\% \textsuperscript{\tiny$\downarrow$}}} 
& 62\% & \underline{93\%} & 12\% & \textbf{\textcolor{blue1}{87\%}} & \textbf{\textcolor{red1}{-6\% \textsuperscript{\tiny$\downarrow$}}} \\

& & & Sign-Flip  
& 49\% & \underline{75\%} & 12\% & \textbf{\textcolor{blue1}{90\%}} & \textbf{\textcolor{darkgreen}{20\% \textsuperscript{\tiny$\uparrow$}}} 
& 22\% & \underline{24\%} & 0\% & \textbf{\textcolor{blue1}{55\%}} & \textbf{\textcolor{darkgreen}{129\% \textsuperscript{\tiny$\uparrow$}}} \\
\hline
\hline

\end{tabular}
\end{table*}

Table \ref{tab:dataset_summary} summarizes the key performance metrics across the four datasets, i.e., the maximum accuracy achieved during training and the final accuracy after \textit{100} rounds. The results indicate that the Fed-LgDb framework consistently achieves higher maximum and final accuracy across all datasets with only a minor exception under the same-value attack on VeRi-776. This deviation is primarily attributed to the overlap in loss values between benign and same-value attack malicious clients caused by the high dimensionality of VeRi-776 that consists of \textit{776} classes. Consequently, some malicious clients can evade the first-stage loss-based filtering, leading to a slight performance reduction of Fed-LgDb compared to FedAA. 

Overall, these findings demonstrate that the Fed-LgDb framework is effective across datasets with varying characteristics and complexity, highlighting its robustness and suitability for FL in heterogeneous and adversarial networks.

\section{Conclusion and Future Work} 
\label{Sec 5}

This paper has proposed Fed-LgDb (Loss-guided and Distance-based Client Selection framework for Robust IoV Federated Learning), a hierarchical two-stage client selection framework for adversarial IoV networks. It combines lightweight loss-guided candidate selection with distance-based client selection using model consistency verification before aggregation to select model updates aligned with the majority of clients. By introducing robustness through candidate selection before local training and model consistency verification before aggregation, the framework effectively mitigates the impact of malicious clients while maintaining computational efficiency. Experimental results across multiple datasets and attack scenarios demonstrate that Fed-LgDb consistently outperforms baseline methods, i.e., FedAvg, Ditto, and FedAA, achieving improved robustness and stable convergence under varying attack conditions. Future work will extend the framework to dynamic IoV networks, incorporating fairness, advanced aggregation, and intelligent techniques, i.e., reinforcement learning and NLP-based reasoning.


\bibliography{mybibliography.bib}{}
\bibliographystyle{IEEEtran}

\end{document}